\documentclass[aps,pra,reprint,amsmath,amssymb,longbibliography,flushbottom,floatfix,superscriptaddress]{revtex4-2}

\usepackage{graphicx}
\usepackage{bm,times}
\usepackage{dcolumn}
\usepackage{xcolor}
\usepackage{placeins}
\usepackage{needspace}
\usepackage[]{hyperref}
\graphicspath{{Figures/}}

\newcommand{\dd}{\mathrm{d}}

\begin{document}

\title{Pairing-fluctuation theory of fermionic superfluidity beyond the ladder approximation:
Popov corrections}

\author{Kaichao Zhang}
\thanks{These authors contributed equally to this work.}
\author{Junru Wu}
\thanks{These authors contributed equally to this work.}
\author{Pengyi Chen}
\author{Dingli Yuan}
\affiliation{Hefei National Research Center for Physical Sciences at the Microscale and School of Physical Sciences,\\
University of Science and Technology of China, Hefei, Anhui 230026, China}
\affiliation{Shanghai Institute for Advance Studies, Shanghai Research Center for Quantum Science and\\
CAS Center for Excellence in Quantum Information and Quantum Physics,\\
University of Science and Technology of China, Shanghai 201315, China}
\affiliation{Hefei National Laboratory, University of Science and Technology of China, Hefei 230088, China}
\author{Lin Sun}
\affiliation{Hefei National Laboratory, University of Science and Technology of China, Hefei 230088, China}
\affiliation{Shanghai Research Center for Quantum Science and\\
CAS Center for Excellence in Quantum Information and Quantum Physics,\\
University of Science and Technology of China, Shanghai 201315, China}
\author{Chuping Li}
\author{Yuxuan Wu}
\author{Qijin Chen}
\thanks{Corresponding author. Email: \href{mailto:qjc@ustc.edu.cn}{qjc@ustc.edu.cn}}
\affiliation{Hefei National Research Center for Physical Sciences at the Microscale and School of Physical Sciences,\\
University of Science and Technology of China, Hefei, Anhui 230026, China}
\affiliation{Shanghai Research Center for Quantum Science and\\
CAS Center for Excellence in Quantum Information and Quantum Physics,\\
University of Science and Technology of China, Shanghai 201315, China}
\affiliation{Hefei National Laboratory, University of Science and Technology of China, Hefei 230088, China}

\begin{abstract}
We extend the pairing-fluctuation theory of fermionic superfluidity
with one bare and one dressed fermion propagator ($G_0G$) beyond the
ladder approximation by incorporating Popov-type pair--pair interactions. Guided by the equations of motion, we identify constituent
fermion exchange between noncondensed pairs and construct a symmetric
pair susceptibility, approximating the term dressing both constituent
fermion lines by a product of their individual exchange corrections. We retain the full self-energy convolution
without the pseudogap approximation, using a hole propagator
$\widetilde G_0$ dressed only by the background self-energy to distinguish
normal-state renormalization from low-energy pairing feedback. Unlike the fully self-consistent $(GG)G$ theory, this
hole propagator does not contain the full pairing feedback. We solve the
resulting equations self-consistently at the transition temperature $T_c$
across the Bardeen--Cooper--Schrieffer (BCS) to Bose--Einstein condensation
(BEC) crossover. Interpolation to unitarity gives $T_c/E_F\simeq0.156$ and
$\mu/E_F\simeq0.405$. In weak coupling, $\mu/E_F$ acquires the
Hartree correction $4k_Fa_F/(3\pi)$, while $T_c$ approaches the BCS
mean-field value. Near unitarity, the single-particle spectrum shows two
branches and depleted low-energy spectral weight, whereas $\widetilde G_0$
retains a single quasiparticle branch. The theory treats
pair--pair interactions and their effects on thermodynamics and
single-particle excitations within the same self-consistent framework.
\end{abstract}

\maketitle

\section{Introduction}
\label{sec:intro}

Superconductivity beyond the weak-coupling Bardeen--Cooper--Schrieffer
(BCS) description occurs in a broad range of materials, including
cuprates, iron-based compounds, organic conductors, and moir\'{e}
systems~\cite{chen2005,chen2024}. Understanding how strong pairing and
fermionic correlations determine the transition temperature and
single-particle excitations is a central problem shared by these systems.
Unlike in weak-coupling BCS theory, pair formation and superfluid
condensation need not occur at the same temperature. A theory must then
account for noncondensed pairs as well as coherent order, yet there is
no consensus description of this strongly correlated
regime~\cite{chen2005,randeria2014,strinati2018,chen2024}.

Ultracold Fermi gases provide a tunable setting in which to test such
theories without the material-specific complications of superconductors.
A Feshbach resonance tunes the attraction from overlapping Cooper pairs
to tightly bound molecules that undergo Bose--Einstein condensation
(BEC)~\cite{chin2010}. At unitarity, where the two-body scattering length $a_F$
diverges, neither weak-coupling BCS theory nor a dilute molecular picture
applies. The observed pseudogap, a depletion of low-energy single-particle
spectral weight above the superfluid transition temperature $T_c$, also
requires a treatment of pairing without long-range
order~\cite{li2024pseudogap}.

A widely used starting point is the ladder approximation, which sums
repeated scattering of two opposite-spin fermions into a pair propagator,
often called the many-body $T$ matrix. Its common variants differ in which
fermion propagators include the self-energy, the interaction-induced
change to single-particle propagation. With $G_0$ denoting a bare
propagator and $G$ a dressed one, $G_0G_0$, $G_0G$, and $GG$ specify the
two constituent fermion lines of the pair susceptibility, the response
to a pairing field. In $(GG)G$, the third $G$ specifies the hole propagator
in the single-particle self-energy, so all three are dressed. Using
these dressed propagators in the pair and self-energy equations feeds
pairing effects back on the fermions~\cite{pini2019}. The $G_0G$
pairing-fluctuation theory can also be derived by truncating the
equations-of-motion hierarchy~\cite{kadanoff1961,chen2005}.

Self-consistency alone does not ensure accuracy. The equations of motion
provide an additional constraint on the approximation. Near
unitarity at $T_c$, the fully self-consistent $(GG)G$ theory has a spectral
peak crossing zero energy near the Fermi surface, rather than a resolved
pairing gap~\cite{pini2019}; its superfluid extension yields an unphysical
weak first-order transition~\cite{haussmann2007}. By contrast, the
$G_0G$ pairing-fluctuation theory retains a pseudogap from noncondensed
pairs. The experimental observation of a pseudogap in the unitary Fermi
gas~\cite{li2024pseudogap}, together with pseudogap phenomena reported
in a range of strongly paired superconductors~\cite{chen2024}, motivates
using $G_0G$ rather than $(GG)G$ as our starting point. Its usual pseudogap
approximation, however, replaces the full momentum- and frequency-dependent
self-energy convolution by a BCS form. It treats the contribution from
pairs near zero total momentum and energy explicitly, but does not retain
the remaining dynamical contributions, limiting quantitative
accuracy~\cite{chen2005,chen2024}. The non-self-consistent $G_0G_0$ theory
lacks feedback of dressed fermions on pair propagation~\cite{nozieres1985,pini2019}.

Pair interactions are already implicit in self-consistent ladder
theories~\cite{pini2019}. They have also been treated explicitly in the
superfluid phase at the Bogoliubov and Popov levels, which describe weakly
interacting bosons and include their interactions with thermally excited
bosons~\cite{pieri2004,popov1987,shi1998,pieri2005}. Popov corrections to
$T_c$ have been studied together with Gorkov--Melik-Barkhudarov (GMB)
corrections from particle--hole screening of the pairing
interaction~\cite{pisani2018gmb}. In that treatment, the internal fermion
lines remain bare, and the correction to the inverse pair propagator is
evaluated at zero external momentum and frequency and included as a
constant shift. This partially self-consistent treatment does not include
the momentum- and frequency-dependent fermion feedback considered here.
Its extension to the superfluid phase also retains an unphysical
back-bending of the order-parameter curve near $T_c$~\cite{pisani2018gap}.

Here we extend the $G_0G$ pairing-fluctuation theory of Chen, Levin, and
co-workers~\cite{chen1998,kosztin1998,chen2005,levin2010,chen2024}, using
the equations-of-motion hierarchy of Kadanoff and Martin~\cite{kadanoff1961}
to identify higher-order corrections of Popov type. These describe exchange
between a propagating pair and thermally excited, noncondensed pairs
in the surrounding medium. The resulting
pair susceptibility treats the two constituent fermion lines symmetrically;
the correction involving both lines is retained as a product of their
individual exchange corrections. We retain the full self-energy
convolution rather than make the pseudogap approximation. We extend the
pair propagator ($T$ matrix) through Popov corrections, while dressing
the originally bare hole propagator only with the background self-energy.

We calculate $T_c$ and the chemical potential $\mu$ across the BCS--BEC
crossover. Interpolation to unitarity gives $T_c/E_F\simeq0.156$ and
$\mu/E_F\simeq0.405$, where $E_F$ is the Fermi energy. Near unitarity
at $T_c$, the single-particle spectrum shows a pronounced low-energy
depletion and two branches. The theory is also intended for application to fermionic
superfluidity in optical-lattice Fermi Hubbard models.

\section{Theoretical formalism}
\label{sec:theory}

\subsection{Model and pairing-fluctuation theory}
\label{sec:model}

We consider a spin-balanced two-component Fermi gas of fermions with mass
$m$ and a contact attraction $g<0$ between opposite spins. We set
$\hbar=k_B=1$ and use the four-momenta $K=(\bm k,i\omega_n)$ for fermions and
$Q=(\bm q,i\Omega_\nu)$ for pairs, with discrete  Matsubara frequencies
$\omega_n=(2n+1)\pi T$ for fermions and $\Omega_\nu=2\nu\pi T$
for pairs. The sums $\sum_K\equiv T\sum_{n,\mathbf{k}}$ and $\sum_Q \equiv T\sum_{\nu,\mathbf{q}}$ run
over momentum and frequency. The bare propagator is
\begin{equation}
  G_0(K)=\frac{1}{i\omega_n-\xi_{\bm k}},\quad
  \xi_{\bm k}=\epsilon_{\bm k}-\mu,\quad
  \epsilon_{\bm k}=\frac{k^2}{2m}.
  \label{eq:G0}
\end{equation}
The bare coupling $g$ is related
to the physical scattering length $a_F$ by the Lippmann-Schwinger relation
\begin{equation}
  \frac1g=\frac{m}{4\pi a_F}-\sum_{\bm k}\frac{1}{2\epsilon_{\bm k}}.
  \label{eq:regularization}
\end{equation}
The dressed propagator is $G^{-1}(K)=G_0^{-1}(K)-\Sigma(K)$, where
$\Sigma$ is the single-particle self-energy. In the ladder approximation of the 
$T$-matrix theories the pair propagator is
\begin{equation}
  t(Q)=\frac{1}{g^{-1}+\chi(Q)},
  \label{eq:t-general}
\end{equation}
with a pair susceptibility $\chi$ built from two fermion lines. The
superfluid instability is given by the Thouless criterion $t^{-1}(0)=0$:
the response to a pair with zero total momentum and frequency diverges,
signaling the onset of condensation.
Together with the number equation
\begin{equation}
  n=2\sum_KG(K) , 
  \label{eq:number}
\end{equation}
it determines $T_c$ and $\mu$ at given density $n$.

In the pairing-fluctuation theory of Chen \textit{et al.}~\cite{chen1998,kosztin1998,chen2005},
\begin{equation}
\begin{aligned}
  \chi(Q)&=\sum_KG(K)G_0(Q-K),\\
  \Sigma(K)&=\sum_Qt(Q)G_0(Q-K).
\end{aligned}
  \label{eq:G0G}
\end{equation}
At $T_c$ the pair propagator diverges at $Q=0$. Its low-energy form is
\begin{equation}
  t^{-1}(Q)\simeq a_0\left(i\Omega_\nu-Bq^2\right),
  \label{eq:t-pole}
\end{equation}
where $a_0>0$ is the inverse residue and $Bq^2$ the dispersion of the
noncondensed pairs. The pole chemical potential, which shifts the pair dispersion relative
to zero energy, vanishes at $T_c$. The pseudogap approximation assumes
that the self-energy convolution is dominated by pairs near $Q=0$ and
replaces $G_0(Q-K)$ by $G_0(-K)$ in Eq.~\eqref{eq:G0G}, giving
\begin{equation}
\begin{aligned}
  \Sigma(K)&\simeq-\Delta_{\rm pg}^2G_0(-K),\\
  \Delta_{\rm pg}^2&=-\sum_Qt(Q)e^{i\Omega_\nu0^+}
  \simeq\frac{1}{a_0}\sum_{\bm q}b(Bq^2),
\end{aligned}
  \label{eq:pg}
\end{equation}
with the Bose function $b(\epsilon)=(e^{\epsilon/T}-1)^{-1}$.
The last expression for $\Delta_{\rm pg}^2$ additionally uses the
small-momentum, low-frequency expansion of $t^{-1}$ in Eq.~\eqref{eq:t-pole};
it is not an approximation to $t$ at all momenta and frequencies. The dressed
propagator then has the BCS form with quasiparticle energy
$E_{\bm k}=\sqrt{\xi_{\bm k}^2+\Delta_{\rm pg}^2}$, and the Thouless
criterion becomes the BCS gap equation,
\begin{equation}
  \frac1g+\sum_{\bm k}\frac{1-2f(E_{\bm k})}{2E_{\bm k}}=0,
  \label{eq:pg-gap}
\end{equation}
where $f(x) = 1/(e^{x/T}+1)$ is the Fermi function. The pseudogap $\Delta_{\rm pg}$ measures the
number of thermally excited noncondensed pairs, via $n_\text{pair} = a_0\Delta_\text{pg}^2$. Equations~\eqref{eq:number},
\eqref{eq:pg}, and \eqref{eq:pg-gap} determine $T_c$, $\mu$, and
$\Delta_{\rm pg}$~\cite{chen2005,chen2024}.

Without the pseudogap approximation, the self-energy in Eq.~\eqref{eq:G0G}
also contains the contribution of large momenta and frequencies associated with the particle-particle continuum, where one has
$t(Q)\simeq4\pi a_F/m$ in the weak coupling regime, with $a_\text{F}$ being the $s$-wave two-body fermion scattering length. This part gives the mean-field
shift
\begin{equation}
  \Sigma_{\rm H}=\frac{4\pi a_F}{m}\,\frac n2=\frac{2\pi a_Fn}{m}.
  \label{eq:hartree}
\end{equation}
This leads to a constant chemical potential shift.  In the susceptibility of Eq.~\eqref{eq:G0G} under the pseudogap approximation, it is understood that such a 
Hartree-like background shift is already absorbed in the chemical
potential~\cite{chen2024}\footnote{In a solid state superconductor, the chemical potential is often measured experimentally rather than calculated from the bottom of the band. This measured chemical potential certainly includes the Hartree shift.}, while the remaining momentum and frequency
dependence of the background self-energy is ignored. Here we retain
the full convolution and use the exchange terms identified below to
construct a symmetric pair susceptibility with an explicit normal-state
background.

\subsection{Equations of motion of the connected correlation functions}
\label{sec:eom}

We use real-time arguments $1=(\bm x_1,t_1)$ and spin labels
$\alpha=\pm$. The single-particle propagator is
$G^\alpha(1,1')=-i\langle T_t\psi_\alpha(1)\psi_\alpha^\dagger(1')\rangle$,
where $T_t$ orders the operators in time, $\psi_\alpha$ annihilates a
fermion of spin $\alpha$, and brackets denote a thermal average.
The $n$-particle propagator $G_n$ is defined with the factor $(-i)^n$ and
the creation operators in reverse order. The connected correlation function
$L_n$ is obtained from $G_n$ by subtracting all disconnected products,
that is, contributions that factor into correlations of smaller particle
groups, with
$L_1=G$. For two particles,
\begin{equation}
\begin{aligned}
  G_2^{\alpha\beta}(12;1'2')={}&G^\alpha(1,1')G^\beta(2,2')\\
  &\hspace*{-1cm}-\delta_{\alpha\beta}G^\alpha(1,2')G^\alpha(2,1')
  +L_2^{\alpha\beta}(12;1'2').
\end{aligned}
  \label{eq:cluster2}
\end{equation}
The connected functions $L_n$ retain their external fermion propagators.
The interaction
$V(1-z)=\delta(t_1-t_z)V(\bm x_1-\bm x_z)$ acts between opposite spins, and
$z^+$ denotes $z$ with the time shifted by $0^+$.

\begin{figure*}[t]
  \centering
  \def\figonegapshift{9.2846875pt}
  \makebox[\textwidth][c]{%
    \raisebox{\dimexpr-.5\height-\figonegapshift\relax}{\makebox[0pt][r]{\Large (a)\hspace{5pt}\hspace{32.061bp}}}%
    \raisebox{\dimexpr-.5\height-\figonegapshift\relax}[\dimexpr.5\height+6.5pt\relax][\dimexpr.5\height+6.5pt\relax]{\includegraphics[scale=1.0]{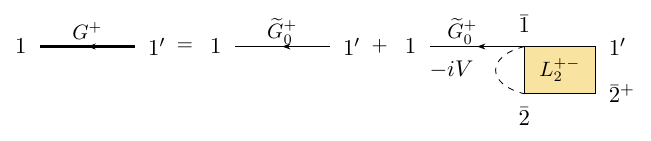}}}\\
  \makebox[\textwidth][c]{%
    \raisebox{\dimexpr-.5\height+\figonegapshift\relax}{\makebox[0pt][r]{\Large (b)\hspace{5pt}}}%
    \raisebox{\dimexpr-.5\height+\figonegapshift\relax}[\dimexpr.5\height+6.5pt\relax][\dimexpr.5\height+0.5pt\relax]{\includegraphics[scale=1.0]{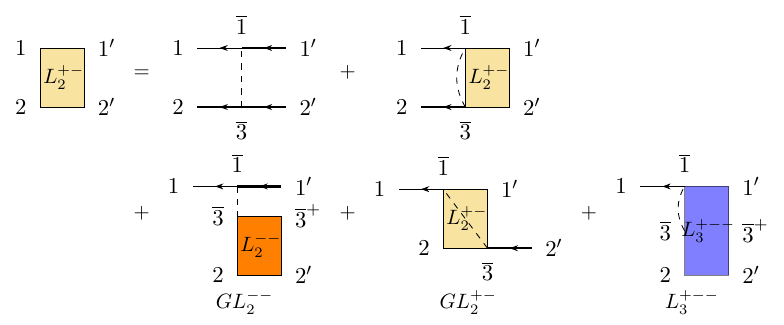}}}\par\vspace{-8.768pt}
  \caption{(a) The single-particle propagator expressed through $L_2^{+-}$,
  Eq.~\eqref{eq:G-eom}. (b) Equation of motion~\eqref{eq:L2-eom} of the two-particle
  connected correlation function $L_2^{+-}$. Thin lines are $\widetilde G_0$, thick lines
  $G$, and dashed lines the interaction between opposite spins. In (b), the first row
  contains the lowest-order scattering diagram and the ladder recursion. The second row
  contains the equal-spin correlation $L_2^{--}$, the connection of the
  interaction to the outgoing end $2'$, and the three-particle connected
  function $L_3^{+--}$. Barred coordinates are integrated.}
  \label{fig:hierarchy}
\end{figure*}

Differentiating $G$ with respect to its first time argument and inserting
Eq.~\eqref{eq:cluster2}, we obtain
\begin{equation}
  \widetilde{\mathcal D}_1G^\alpha(1,1')=\delta(1-1')
  -i\!\int\!\dd z\,V(1-z)L_2^{\alpha,-\alpha}(1z;1'z^+),
  \label{eq:G-eom}
\end{equation}
where $\widetilde{\mathcal D}_1=i\partial_{t_1}-\hat T_1-\Sigma_{\rm H}^{(0)}(1)$
contains the kinetic energy $\hat T$ and the bare Hartree term
$\Sigma_{\rm H}^{(0)}(1)=-i\int\dd z\,V(1-z)G^{-\alpha}(z,z^+)$. Spin labels
on $\widetilde{\mathcal D}$ and $\widetilde G_0$ are suppressed because the
gas is spin balanced; subscripts on $\widetilde{\mathcal D}$ label coordinates. For a
uniform contact gas, this lowest-order self-energy contribution is a
constant Hartree shift, independent of momentum and frequency. The
physical mean-field shift~\eqref{eq:hartree} is generated by the ladder sum
inside $L_2$. The inverse of $\widetilde{\mathcal D}$ has the Hartree propagator
$\widetilde G_0$ as its integral kernel, with
$\widetilde{\mathcal D}_1\widetilde G_0(1,2)=\delta(1-2)$. For the uniform gas,
\begin{equation*}
  \widetilde G_0(K)=
  \frac{1}{i\omega_n-\xi_{\bm k}-\Sigma_{\rm H}^{(0)}}.
\end{equation*}
Equation~\eqref{eq:G-eom} is shown in Fig.~\ref{fig:hierarchy}(a).

The same procedure applied to $L_2^{+-}$ gives the exact equation
\begin{equation}
  \widetilde{\mathcal D}_1L_2^{+-}(12;1'2')
  =-i\!\int\!\dd z\,V(1-z)\,\mathcal K_{2;1}^{+-}(12;1'2'\mid z),
  \label{eq:L2-eom}
\end{equation}
Here the subscript $n;a$ of $\mathcal K$ specifies the $n$-particle function
$L_n$ and the incoming end $a$ whose time is differentiated. Spin
superscripts specify the spin component of $L_n$.
Using $G^\alpha_{ij}\equiv G^\alpha(i,j)$, we write the kernel as
\begin{equation}
\begin{aligned}
  \mathcal K_{2;1}^{+-}={}&-G^+_{11'}G^-_{2z^+}G^-_{z2'}-G^-_{2z^+}L_2^{+-}(1z;1'2')\\
  &  -G^-_{z2'}L_2^{+-}(12;1'z^+)+G^+_{11'}L_2^{--}(2z;2'z^+)\\
  &  +L_3^{+--}(12z;1'2'z^+).
\end{aligned}
\label{eq:K2}
\end{equation}
To obtain it, we decompose the three-particle propagator into connected
parts and use the single-particle equation of motion to evaluate the time
derivative of $G^+G^-$. The equal-time delta-function terms from
differentiating the time ordering and the disconnected products then cancel, and we move the bare Hartree term to
the left-hand side. The five terms are shown in Fig.~\ref{fig:hierarchy}(b).

If only the first two terms of Eq.~\eqref{eq:K2} are kept, inverting
$\widetilde{\mathcal D}_1$ gives an integral equation in which the pair
propagates with the line $\widetilde G_0$ for fermion 1 and the line $G$ for
fermion 2 between successive interactions. The following $t$-matrix equations
are written in terms of the bare propagator $G_0$, with the constant Hartree
contribution included in the self-energy. After removing the external single-particle propagators and
transforming to Matsubara frequencies, this ladder gives the pair
propagator~\eqref{eq:t-general} with the susceptibility of
Eq.~\eqref{eq:G0G}, and Eq.~\eqref{eq:G-eom} gives the corresponding
self-energy. This truncation underlies both the derivation of BCS theory by Kadanoff
and Martin~\cite{kadanoff1961} and the pairing-fluctuation
theory~\cite{chen1998,kosztin1998,chen2005}. The remaining three terms
lie beyond the ladder. The third term connects the interaction to the
outgoing end of fermion 2. The fourth contains the correlation of two
equal-spin fermions, $L_2^{--}$, which is itself generated by the
opposite-spin interaction. The fifth contains the connected three-particle
function $L_3^{+--}$, with its third pair of ends contracted to the
interaction point $(z,z^+)$. These terms describe how the pair formed by
fermions 1 and 2 interacts with the other fermions of the medium beyond the
ladder.

\begin{figure}[tbh]
  \centering
  \includegraphics[width=0.71\columnwidth,clip]{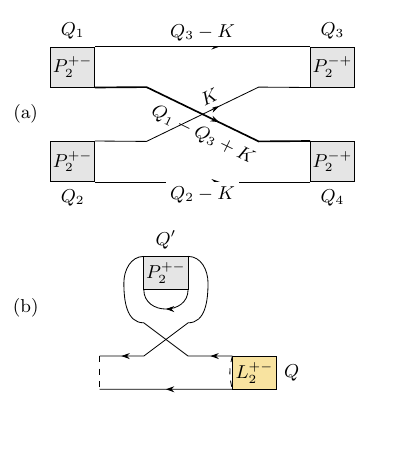}
  \vspace*{-1.cm}
  \caption{(a) Four-momentum routing of the exchange kernel~\eqref{eq:u}.
  $Q_1,Q_2$ are incoming and $Q_3,Q_4$ outgoing. Internal thin and thick
  lines are $G_0$ and $G$, respectively.
  (b) Closing one pair with $(Q_1,Q_2;Q_3,Q_4)=(Q',Q;Q',Q)$ gives the
  medium-pair feedback~\eqref{eq:PiP}. We remove the four external fermion
  propagators from $L_2$ to define the gray $P_2$ blocks; the yellow $L_2$
  block retains them.}
  \label{fig:exchange}
\end{figure}

\subsection{Three-particle correlations and fermion exchange}
\label{sec:exchange}

The three-particle function obeys an equation of the same form,
\begin{multline}
  \widetilde{\mathcal D}_aL_3(123;1'2'3')\\
  =-i\!\int\!\dd z\,V(a-z)\,
  \mathcal K_{3;a}(123;1'2'3'\mid z),
  \label{eq:L3-eom}
\end{multline}
where $a=1,2,3$ labels the incoming end that is differentiated. The kernel follows
from the connected decomposition of the four-particle Green's function
$G_4$, using the equations of motion already obtained for $G$ and $L_2$.
The equal-time delta-function terms and the disconnected products of four single-particle
fermion propagators cancel, leaving four classes,
\begin{equation}
  \mathcal K_{3;a}=\mathcal K_{3;a}^{[112]}+\mathcal K_{3;a}^{[22]}
  +\mathcal K_{3;a}^{[13]}+\mathcal K_{3;a}^{[4]},
  \label{eq:K3-classes}
\end{equation}
Square-bracket superscripts specify the particle numbers of the connected
blocks: $[112]$, $[22]$, $[13]$, and $[4]$ denote $G^2L_2$, $L_2L_2$,
$GL_3$, and $L_4$, respectively, with $L_1=G$.
The hierarchy is still exact at this stage,
and the four-particle function $L_4$ in turn couples to $L_5$.
Appendix~\ref{app:L3} shows the diagrammatic expansion of $L_3^{+--}$
at its second incoming end, which has spin $-$.

\begin{figure*}[t]
  \centering
  \def\figthreegapshift{6.7753125pt}
  \makebox[\textwidth][c]{%
    \raisebox{\dimexpr-.5\height-\figthreegapshift\relax}{\makebox[0pt][r]{\makebox[14pt][c]{\small (a)}\hspace{5pt}}}%
    \raisebox{\dimexpr-.5\height-\figthreegapshift\relax}[\dimexpr.5\height+4.625pt\relax][\dimexpr.5\height+4.625pt\relax]{\includegraphics[width=0.74\textwidth]{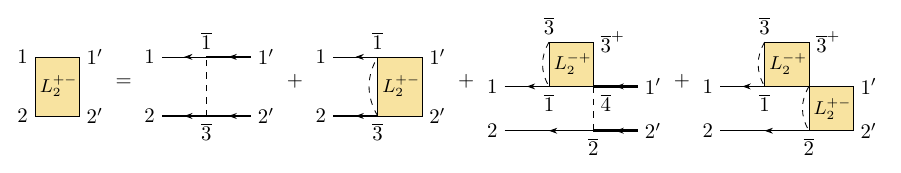}}}\\[2pt]
  \makebox[\textwidth][c]{%
    \makebox[0pt][l]{\hspace{0.12\textwidth}%
      \raisebox{\dimexpr-.5\height+\figthreegapshift\relax}{\makebox[0pt][r]{\makebox[14pt][c]{\small (b)}\hspace{5pt}}}}%
    \raisebox{\dimexpr-.5\height+\figthreegapshift\relax}[\dimexpr.5\height+4.625pt\relax][\dimexpr.5\height+4.625pt\relax]{\includegraphics[width=0.98\textwidth]{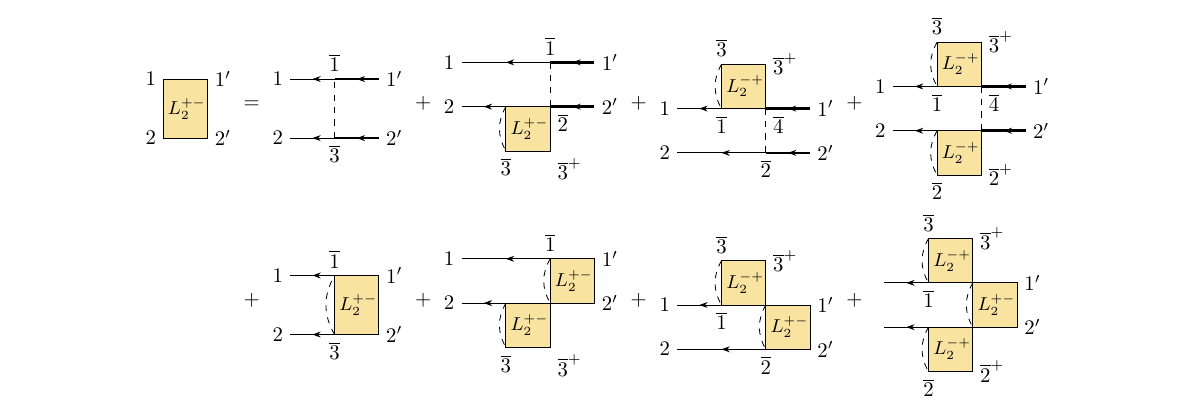}}}\par\vspace{-14.452pt}
  \caption{(a) Equation for $L_2^{+-}$ with the ladder and the two
  feedback terms of Fig.~\ref{fig:exchange}(b).
  (b) Symmetrized equation used in this work. The upper row contains the
  source terms for the propagating pair: the lowest-order scattering
  diagram, exchange with a medium pair on either constituent fermion line, and
  the formal double-exchange contribution on both lines.
  The lower row contains the iterative terms, each with an uncontracted
  $L_2^{+-}$ block on the right: the ladder, the two single-line exchange
  feedbacks followed by ladder scattering, and the formal three-pair
  contribution. Each diagram carries the sign of the corresponding
  fermion permutation. The four source terms and their iterative counterparts
  appear in the same order in the two rows.}
  \label{fig:pair-feedback}
\end{figure*}

The products of two two-particle blocks contain the exchange of constituent
fermions between pairs. For $L_3^{+--}$ differentiated at its second
incoming end, the class $\mathcal K_{3;2}^{[22]}$ contains, for example, the
term
\begin{equation}
  -L_2^{+-}(12;z^+2')\,L_2^{+-}(z3;1'3').
  \label{eq:exchange-term}
\end{equation}
The pair that enters with fermions 1 and 2 emits a $+$ fermion at $z$, which
is absorbed by the pair entering with fermion 3. This second pair emits the
outgoing $+$ fermion at $1'$, and the two pairs thus exchange their $+$
constituent fermions.

In Eq.~\eqref{eq:K2}, the third fermion's incoming and outgoing coordinates
in $L_3^{+--}$ are set to $(3,3')=(w,w^+)$, where $w$ denotes the interaction
coordinate of the two-particle equation. The second block in
Eq.~\eqref{eq:exchange-term} then becomes $L_2^{+-}(zw;1'w^+)$.

The gray block $P_2^{\alpha\beta}$ denotes $L_2^{\alpha\beta}$ with its
four external single-particle propagators removed. The subscript counts
fermions, and the superscripts give their spins. The yellow $L_2$ blocks
retain these external propagators. For the contact interaction, the ladder
approximation to this block, called amputated because its external
propagators have been removed, is the pair propagator $t(Q)$.

With the momentum routing of Fig.~\ref{fig:exchange}(a), the four fermion
lines connecting the gray pair blocks give the exchange kernel
\begin{equation}
\begin{aligned}
  u(Q_1,Q_2;Q_3,Q_4)={}&\sum_KG_0(K)G(Q_3-K)\\
  &\times G(Q_1-Q_3+K)G_0(Q_2-K),
\end{aligned}
  \label{eq:u}
\end{equation}
with incoming pair momenta $Q_1,Q_2$, outgoing $Q_3,Q_4$, and
$Q_1+Q_2=Q_3+Q_4$. The lines $G_0$ are the bare propagators on the
differentiated ends, and the internal lines $G$ come from the connected blocks.
Replacing the internal $G$ lines by $G_0$ gives the single-exchange
(Born) interaction between composite pairs~\cite{pieri2000}. The additional
pair interactions generated by fermion feedback are discussed in
Appendix~\ref{sec:bec-limit}. Connecting the incoming and outgoing
legs of one pair through a medium pair propagator $t(Q')$,
as in Fig.~\ref{fig:exchange}(b), with $(Q_1,Q_2;Q_3,Q_4)=(Q',Q;Q',Q)$, gives
the contribution of the medium pairs to the pair susceptibility,
\begin{equation}
\begin{aligned}
  \Pi_{\rm P}(Q)&=\sum_{Q'}u(Q',Q;Q',Q)\,t(Q')\\
  &=\sum_{K,Q'}t(Q')\,G_0(K)G(K)\,G_0(Q-K)\,G(Q'-K).
\end{aligned}
\label{eq:PiP}
\end{equation}
Here $\Pi_{\rm P}$ is defined for a single exchanged line, and we write the
factor from the two equivalent lines separately below. The resulting
equation for $L_2^{+-}$ is shown in Fig.~\ref{fig:pair-feedback}(a). In a dilute
Bose gas the analogous contraction of the boson--boson interaction with the
thermal bosons gives the Hartree--Fock self-energy of the Popov
approximation~\cite{popov1987,shi1998}. Equation~\eqref{eq:PiP} is its
analog for composite pairs in the normal state.

\subsection{Symmetric pair susceptibility and hole propagator}
\label{sec:popov}

We write the contribution~\eqref{eq:PiP} as
\begin{equation}
\begin{aligned}
  D(K)&=G_0(K)G(K)\sum_{Q'}t(Q')G(Q'-K),\\
  \Pi_{\rm P}(Q)&=\sum_KD(K)G_0(Q-K).
\end{aligned}
  \label{eq:D}
\end{equation}
The convolution $\sum_{Q'}t(Q')G(Q'-K)$ has the form of a self-energy,
but is not the single-particle self-energy $\Sigma$ entering the Dyson
equation for $G$. It uses $G$ as the hole propagator, whereas $\Sigma$,
defined below in Eq.~\eqref{eq:Sigma}, uses $\widetilde G_0$. Thus $D(K)$ denotes an exchange correction to a constituent fermion line of the
pair susceptibility, rather than an insertion of $\Sigma$. In general,
$D\ne G-G_0$, because the two convolutions contain different hole
propagators. Motivated by the equivalent exchange corrections on the two
constituent fermion lines, we adopt an approximation symmetric under their interchange
\begin{equation}
\begin{aligned}
  \chi_{\rm P}(Q)={}&\chi_{00}(Q)+2\Pi_{\rm P}(Q)+\sum_KD(K)D(Q-K)\\
  ={}&\sum_K\bigl[G_0(K)+D(K)\bigr]\\
  &\times\bigl[G_0(Q-K)+D(Q-K)\bigr],
\end{aligned}
\label{eq:chiP}
\end{equation}
with $\chi_{00}(Q)=\sum_KG_0(K)G_0(Q-K)$, and the pair propagator
$t^{-1}(Q)=g^{-1}+\chi_{\rm P}(Q)$. The factor 2 counts the two lines. In the
last term of Eq.~\eqref{eq:chiP} the propagating pair exchanges fermions with
two medium pairs, so that three pairs are involved. Such a term belongs to
a three-pair interaction vertex with three incoming and three outgoing
pair legs (six points). Connecting two incoming--outgoing pair channels
to medium pair propagators produces this correction, which lies beyond the
level of the hierarchy treated explicitly here. We include it in the
factorized form of Eq.~\eqref{eq:chiP}, shown by the last source and iterative
diagrams of Fig.~\ref{fig:pair-feedback}(b), without deriving it from the next level of the
hierarchy. Appendix~\ref{app:sixpoint} explains this formal six-point
structure and its factorized contraction. This term is required to recover
the $W\equiv1$ limit discussed below.

Within the present approximation, we write the fermion self-energy in
the convolution form
$\Sigma(K)=\sum_Qt(Q)\mathcal G(Q-K)$, where $\mathcal G$ is the hole
propagator. It describes the opposite-spin fermion with four-momentum
$Q-K$ that accompanies the external fermion $K$ in a pair of total
four-momentum $Q$. Its choice determines how the pairs act back on the fermions~\cite{levin2010,pini2019}.
With $\mathcal G=G_0$, one recovers the self-energy expression in
Eq.~\eqref{eq:G0G}. The static background shift then enters $G$ but not
$G_0$, as discussed in Sec.~\ref{sec:model}. The pseudogap approximation
avoids this mismatch by absorbing the shift into a common effective
chemical potential and omitting the remaining momentum and frequency
dependence of the background.
With $\mathcal G=G$, as in the fully
self-consistent $T$-matrix theory~\cite{haussmann1994,haussmann2007}, the
hole propagator is dressed by the same low-energy pairs, which tends to fill
the pseudogap~\cite{pini2019}. Neither choice separates the two physically
different parts of $t$. The $T$ matrix contains both low-energy pairing contributions and
normal-state renormalization of single-particle energies and lifetimes. Its low-energy pole~\eqref{eq:t-pole} describes
long-lived noncondensed pairs and, acting on the fermions, produces the
pseudogap. The scattering continuum and damped pair fluctuations produce
normal-state self-energy shifts, mass renormalization, and damping. They
also contribute the mean-field shift~\eqref{eq:hartree}.

We distinguish these contributions approximately through a
momentum-dependent weight $0\le W(q)\le1$,
\begin{equation}
\begin{aligned}
  t(Q)&=t_{\rm pair}(Q)+t_{\rm bg}(Q),\\
  t_{\rm pair}(Q)&=\bigl[1-W(q)\bigr]t(Q),\quad
  t_{\rm bg}(Q)=W(q)\,t(Q),
\end{aligned}
  \label{eq:partition}
\end{equation}
and define the background self-energy $\Sigma_{\rm H}(K)$, which includes
momentum- and frequency-dependent renormalization and reduces to the
physical Hartree shift~\eqref{eq:hartree} in weak coupling. We retain the
notation $\widetilde G_0$ for the hole propagator dressed only by the
background self-energy generated by $t_{\rm bg}$,
\begin{equation}
\begin{aligned}
  \Sigma_{\rm H}(K)&=\sum_QW(q)\,t(Q)\,\widetilde G_0(Q-K),\\
  \widetilde G_0^{-1}(K)&=G_0^{-1}(K)-\Sigma_{\rm H}(K).
\end{aligned}
  \label{eq:GFL}
\end{equation}
The fermion self-energy uses the full pair propagator and the hole
propagator $\widetilde G_0$,
\begin{equation}
  \Sigma(K)=\sum_Qt(Q)\,\widetilde G_0(Q-K).
  \label{eq:Sigma}
\end{equation}
This occupation-based partition does not separate low and high
frequencies: at a given momentum, both weighted terms retain
the frequency structure of $t$. We define $W(q)$ in Sec.~\ref{sec:W}.

The limits $W=0$ and $W=1$ clarify the role of the hole propagator $\widetilde G_0$. For $W\equiv0$, $\widetilde G_0=G_0$ and Eq.~\eqref{eq:Sigma} reduces to
the self-energy of Eq.~\eqref{eq:G0G}. For $W\equiv1$, $\widetilde G_0=G$, so that
$\sum_{Q'}t(Q')G(Q'-K)=\Sigma(K)$ and, by the Dyson equation,
$D=G_0\Sigma G=G-G_0$. Equation~\eqref{eq:chiP} then becomes
$\chi_{\rm P}=\sum_KG(K)G(Q-K)$, and the theory reduces to the fully
self-consistent $(GG)G$ $T$ matrix~\cite{haussmann1994,haussmann2007,pini2019}.
Recovering this limit requires the term quadratic in $D$.

Away from this limit, the hole propagator is $\widetilde G_0$ rather
than $G$, and the susceptibility contains $G_0+D$ rather than $G$.
The distinction from $(GG)G$ is therefore in the pairing feedback, not
in whether both constituent fermion lines are renormalized. The full $t$ still
enters the self-energy.

\Needspace*{24\baselineskip}
Collecting Eqs.~\eqref{eq:number} and \eqref{eq:D}--\eqref{eq:Sigma}, the
Popov theory at $T_c$ consists of
\begin{equation}
\begin{aligned}
  G^{-1}(K)={}&G_0^{-1}(K)-\sum_Qt(Q)\widetilde G_0(Q-K),\\
  \widetilde G_0^{-1}(K)={}&G_0^{-1}(K)-\sum_QW(q)t(Q)\widetilde G_0(Q-K),\\
  D(K)={}&G_0(K)G(K)\sum_{Q'}t(Q')G(Q'-K),\\
  t^{-1}(Q)={}&\frac{m}{4\pi a_F}-\sum_{\bm k}\frac{1}{2\epsilon_{\bm k}}\\
  &\hspace{-6em}+\sum_K\bigl[G_0(K)+D(K)\bigr]\bigl[G_0(Q-K)+D(Q-K)\bigr],\\
  t^{-1}(0)={}&0,\qquad n=2\sum_KG(K)e^{i\omega_n0^+},
\end{aligned}
\label{eq:closure}
\end{equation}
where the first line of the equation for $t^{-1}$ is $1/g$ from
Eq.~\eqref{eq:regularization}. These equations are solved together with the occupation-based
definition of $W$ and the low-energy coefficients $a_0,B$ given in
Sec.~\ref{sec:W}.

\subsection{Background weight and the propagator \texorpdfstring{$\widetilde G_0$}{G0-tilde}}
\label{sec:W}

The weight $W(q)$ compares the occupation of ideal pairs with dispersion
$Bq^2$ to the full pair occupation obtained by summing $t$ over frequency
at equal times. We define
\begin{equation}
\begin{aligned}
  \Phi(q)&=T\sum_\nu e^{i\Omega_\nu0^+}t(\bm q,i\Omega_\nu),\\
  n_b(q)&=-a_0\,{\rm Re}\,\Phi(q),\qquad
  n_{\rm ideal}(q)=b(Bq^2),\\
  W(q)&=1-\frac{n_{\rm ideal}(q)}{n_b(q)}.
\end{aligned}
\label{eq:W}
\end{equation}
The parameters $a_0$ and $B$ are obtained from the expansion
$\chi_{\rm P}(Q)-\chi_{\rm P}(0)\simeq a_0i\Omega_\nu-a_0Bq^2$ of the current
solution, which reproduces Eq.~\eqref{eq:t-pole}. The weight is recalculated from the full pair propagator at each
iteration. The occupations and their momentum dependence are discussed
in Appendix~\ref{app:background-weight}.

\Needspace*{9\baselineskip}
\section{Numerical results}
\label{sec:results}
\setlength{\textfloatsep}{14pt plus 2pt minus 2pt}
\setlength{\floatsep}{10pt plus 2pt minus 2pt}

We use the Fermi momentum $k_F=(3\pi^2n)^{1/3}$, the Fermi energy
$E_F=k_F^2/(2m)$, the Fermi temperature $T_F=E_F$ in our units, and the
coupling $1/(k_Fa_F)$. For the thermodynamic
results, we solve
Eqs.~\eqref{eq:closure} self-consistently at fixed density with the full
momentum and Matsubara-frequency dependence, without a low-energy expansion
of $t$ in the self-energies, and update the weight $W$ together with $t$.

For comparison we also show the fully self-consistent $(GG)G$ theory, the
limit $W\equiv1$ of Eq.~\eqref{eq:closure}, solved with full convolutions.
Its transition temperature agrees with the values of Ref.~\cite{pini2019} at
$1/(k_Fa_F)=-1$, $-0.5$, $0$, $0.5$, and $1$, with relative differences below $0.2\%$.

\Needspace*{11\baselineskip}
\subsection{Transition temperature and chemical potential}
\label{sec:tc}

\begin{figure}[!t]
  \centering
  \includegraphics[width=0.9\columnwidth,clip]{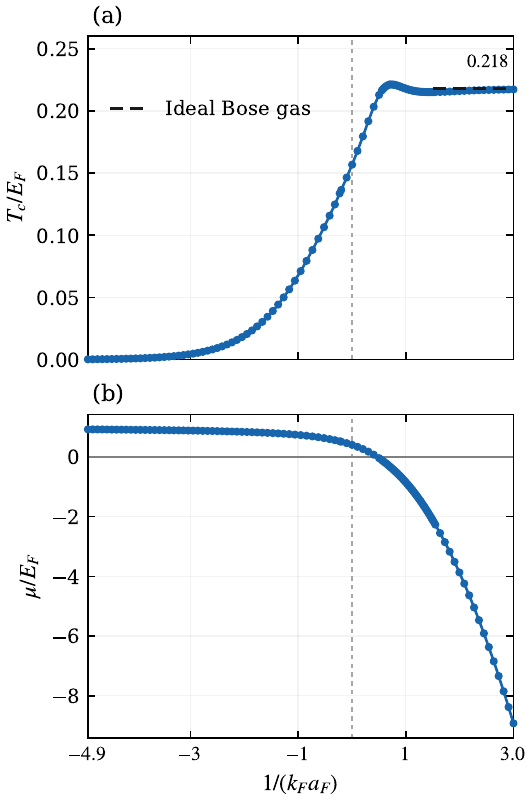}
  \caption{(a) Transition temperature $T_c/E_F$ and (b) chemical potential
  $\mu/E_F$ at $T_c$ as functions of $1/(k_Fa_F)$, for the Popov theory,
  Eq.~\eqref{eq:closure}. The black dashed line marks the ideal-Bose-gas value
  $T_c^{\rm BEC}=0.218E_F$, and the gray vertical line unitarity.}
  \label{fig:tc-mu}
\end{figure}

Figure~\ref{fig:tc-mu} shows $T_c$ and $\mu$ throughout the crossover. On
the BCS side $T_c$ decreases exponentially. Linear interpolation of the
numerical results to unitarity gives
$T_c/E_F=0.156$ and $\mu/E_F=0.405$. On the BEC side of unitarity,
$T_c$ reaches a maximum $T_c/E_F=0.2212$ at
$1/(k_Fa_F)\simeq0.70$, about $1.015\,T_c^{\rm BEC}$. It
then passes through a shallow minimum, $T_c/E_F\simeq0.215$ near
$1/(k_Fa_F)\simeq1.45$, and approaches $T_c^{\rm BEC}$ from below. At $1/(k_Fa_F)=3$ we find
$T_c/T_c^{\rm BEC}=0.9965$.

The chemical potential follows the Hartree form on the BCS side
(Sec.~\ref{sec:bcs}), changes sign at $1/(k_Fa_F)\simeq0.47$,
and approaches $-\varepsilon_0/2$ in the BEC limit, where
$\varepsilon_0=1/(ma_F^2)$ is the binding energy of a pair. We analyze the
bosonic chemical potential $\mu_B=2\mu+\varepsilon_0$ and the effective
interaction between pairs in
Appendix~\ref{sec:bec-limit}.

\subsection{Comparison at unitarity}
\label{sec:unitarity}

\begin{table}[tbh]
\caption{Transition temperature and chemical potential at $T_c$ for the
homogeneous gas at unitarity. The $T$-matrix variants are labeled
$(G^{(a)}G^{(b)})G^{(c)}$, where the first two
propagators enter the pair susceptibility and the third the self-energy.
For the present theory the values are interpolated to unitarity.}
\label{tab:unitarity}
\begin{ruledtabular}
\begin{tabular}{lll}
Method & $T_c/E_F$ & $\mu/E_F$\\
\hline
Popov theory, this work & 0.156 & 0.405\\
$(G_0G_0)G_0$~\cite{perali2002} & 0.243 & 0.366\\
$(GG)G_0$~\cite{pini2019} & 0.145 & 0.573\\
$(GG)G$~\cite{haussmann1993,haussmann1994} & 0.151 & 0.400\\
Luttinger--Ward~\cite{haussmann2007} & 0.160 & 0.394\\
QMC (Burovski et al.)~\cite{burovski2006,burovski2008} & 0.152(7) & 0.493(14)\\
Lattice MC~\cite{goulko2010} & 0.171(5) & 0.429(9)\\
QMC (Richie-Halford et al.)~\cite{richiehalford2020} & 0.16(2) & \\
Ku et al. (Exp.)~\cite{ku2012} & 0.167(13) & $0.42(1)^{a}$\\
Li et al. (Exp.)~\cite{li2024pseudogap} & $\simeq0.17$ & $0.416(5)^{b}$\\
\end{tabular}
\end{ruledtabular}
\begin{flushleft}
\footnotesize
$^{a}$ Maximum near the transition, at $T/T_F=0.171(10)$~\cite{ku2012}.\\
$^{b}$ Value from the equation of state at $T/T_c=1.00(2)$, listed in Extended Data Table 1 of
Ref.~\cite{li2024pseudogap}.
\end{flushleft}
\end{table}

In Table~\ref{tab:unitarity} we compare our values at unitarity with other
theories, quantum Monte Carlo calculations, and experiment. Our
$T_c/E_F\simeq0.156$ is close to the fully self-consistent $T$-matrix values
$0.151$--$0.160$~\cite{haussmann1993,haussmann1994,haussmann2007}, lies within the
experimental uncertainty of $0.167(13)$~\cite{ku2012}, and lies within the
spread $0.15$--$0.17$ of the Monte Carlo
results~\cite{burovski2006,goulko2010,richiehalford2020,burovski2008}.
Li et al.~\cite{li2024pseudogap} also identify the onset of pair condensation
near $T_c/T_F\simeq0.17$ and list the chemical potential
$\mu/E_F=0.416(5)$, obtained from the equation of state at $T/T_c=1.00(2)$,
in their Extended Data Table 1.
Our chemical potential is close to the self-consistent $T$-matrix values
and below the experimental estimates and the Monte Carlo values
$0.43$--$0.49$. The maximum chemical potential reported in
Ref.~\cite{ku2012} occurs near, rather than exactly at, the transition
(see the table footnote).

\subsection{Weak- and strong-coupling limits}
\label{sec:limits}

\subsubsection{Weak-coupling limit}
\label{sec:bcs}

In weak coupling, for momenta of order $k_F$, the pair propagator
reduces to $t(Q)\simeq4\pi a_F/m$. Pairs near zero total momentum and
frequency contribute a pseudogap that vanishes exponentially with
$1/(k_F|a_F|)$. Since $W\simeq1$ for momenta of order $k_F$
(Appendix~\ref{app:background-weight}), the background self-energy
$\Sigma_{\rm H}(K)$, the total self-energy $\Sigma(K)$, and the exchange
convolution $\sum_{Q'}t(Q')G(Q'-K)$ all reduce to the mean-field shift $\Sigma_{\rm H}$ of Eq.~\eqref{eq:hartree}. With
$G_{\rm H}(K)=(i\omega_n-\xi_{\bm k}-\Sigma_{\rm H})^{-1}$ one has
$G\simeq \widetilde G_0\simeq G_{\rm H}$, and Eq.~\eqref{eq:D} gives
$D\simeq G_0G_{\rm H}\Sigma_{\rm H}=G_{\rm H}-G_0$. Hence
\begin{equation}
  \chi_{\rm P}(Q)\simeq\sum_KG_{\rm H}(K)\,G_{\rm H}(Q-K).
  \label{eq:chi-weak}
\end{equation}
Both lines of the pair carry the same shift, which is therefore absorbed into
the effective chemical potential $\tilde\mu=\mu-\Sigma_{\rm H}$. The Thouless
criterion thus becomes the BCS equation for $T_c$ at chemical potential
$\tilde\mu$, while the number equation gives $\tilde\mu=E_F$ for
$T_c\ll E_F$. Therefore
\begin{equation}
\begin{aligned}
  T_c&\to T_c^{\rm BCS}=\frac{8e^{\gamma-2}}{\pi}E_F
  \exp\!\left(\frac{\pi}{2k_Fa_F}\right),\\
  \frac{\mu}{E_F}&=1+\frac{4}{3\pi}k_Fa_F+O\bigl((k_Fa_F)^2\bigr),
\end{aligned}
  \label{eq:weak}
\end{equation}
where $\gamma$ is Euler's constant. The mean-field shift changes $\mu$ but not
$T_c$ at leading order.
The pseudogap approximation recovers $T_c^{\rm BCS}$ using an effective
chemical potential, but does not separately determine the Hartree
correction to the thermodynamic chemical potential.

\begin{figure}[tbh]
  \centering
  \includegraphics[width=\columnwidth]{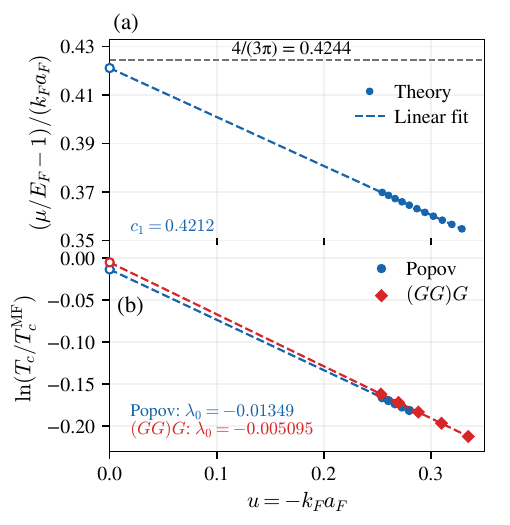}
  \vspace*{-0.6cm}
  \caption{Weak-coupling fits as functions of $u=-k_Fa_F$.
  (a) Chemical-potential correction $(\mu/E_F-1)/(k_Fa_F)$.
  The dashed line fits the displayed correction, corresponding to
  $\mu/E_F=1+c_1v+c_2v^2$, with $v=k_Fa_F$; the horizontal dashed
  line marks the limit $4/(3\pi)$.
  (b) $\ln(T_c/T_c^{\rm MF})$ for the Popov and $(GG)G$ theories.
  Dashed lines show the linear fits~\eqref{eq:lnR}, and open circles
  at $u=0$ the intercepts $\lambda_0$. All fits use only the displayed
  data points, with equal weights and unconstrained intercepts.}
  \label{fig:weak-mu}
\end{figure}

To test Eq.~\eqref{eq:weak}, we fit the chemical potential in the BCS regime
to $\mu/E_F=1+c_1v+c_2v^2$, with $v=k_Fa_F$.
The linear term of the fitted chemical-potential curve, shown in
normalized form in Fig.~\ref{fig:weak-mu}(a), has coefficient $c_1=0.4212$, which differs by $0.0032$ from the Hartree
coefficient $c_1^{\rm H}=4/(3\pi)=0.4244$.
The second-order interaction correction to the dilute Fermi-gas
chemical potential, known as the Galitskii coefficient, is not recovered:
the quadratic term of the same fitted curve has coefficient $c_2=0.2020$,
below the theoretical value
$c_2^{\rm Gal}=4(11-2\ln2)/(15\pi^2)=0.2598$~\cite{galitskii1958,pini2019}
by $0.0578$, or about $22\%$.

For the transition temperature we compare with the
BCS--Leggett mean-field value $T_c^{\rm MF}$ at the same $1/(k_Fa_F)$, obtained from the gap
equation~\eqref{eq:pg-gap} with $\Delta_{\rm pg}=0$ and the free-fermion
number equation. This mean-field value contains no Hartree shift and tends to
$T_c^{\rm BCS}$ of Eq.~\eqref{eq:weak}. If $T_c$ and $T_c^{\rm MF}$ have the same leading
exponent, their ratio behaves as
\begin{equation}
  \ln(T_c/T_c^{\rm MF})=\lambda_0+\lambda_1u+O(u^2),\qquad u=-k_Fa_F,
  \label{eq:lnR}
\end{equation}
where $e^{\lambda_0}$ is the ratio of the prefactors and $\lambda_1$ the difference
of the corrections of order $k_Fa_F$ in the exponents.
The linear fits in Fig.~\ref{fig:weak-mu}(b), with unconstrained intercepts,
give weak-coupling extrapolations $T_c/T_c^{\rm MF}=e^{\lambda_0}$ of $0.987$
for the Popov theory and $0.995$ for $(GG)G$. Both are within $1.4\%$
of unity, consistent with the BCS mean-field limit of Eq.~\eqref{eq:weak}.

\subsubsection{Strong-coupling limit}

In the BEC limit, $T_c$ approaches the ideal-Bose-gas value and
$\mu\to-\varepsilon_0/2$, as shown in Fig.~\ref{fig:tc-mu}.
The residual pair interaction contained in the fermion feedback is
analyzed in Appendix~\ref{sec:bec-limit}.

\subsection{Self-energies and single-particle spectra}
\label{sec:spectra}

The preceding thermodynamic calculations were performed on the
imaginary-frequency (Matsubara) axis. Here we evaluate the self-energy
convolutions directly on the real-frequency axis with the occupation
weight $W(q)$ of Eq.~\eqref{eq:W}; no analytic continuation of Matsubara
data is used. The superscript $R$ denotes retarded quantities, and real
frequencies $\omega$ are measured relative to the chemical potential.

\begin{figure}[tb]
  \centering
  \includegraphics[width=0.9\columnwidth]{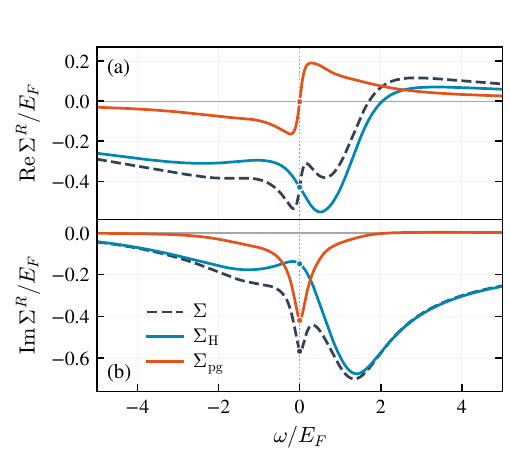}
  \vspace*{-0.3cm}
  \caption{Real-frequency self-energy at the Fermi surface in the Popov
  theory: (a) real and (b) imaginary parts of the total self-energy
  $\Sigma^R$, the background self-energy $\Sigma_{\rm H}^R$, and their
  difference $\Sigma_{\rm pg}^R=\Sigma^R-\Sigma_{\rm H}^R$, in units of
  $E_F$. Here $T_c/E_F\simeq0.157$, $1/(k_Fa_F)\simeq0.0402$, and
  $\mu/E_F\simeq0.410$. The Fermi surface is defined by
  ${\rm Re}\,[G^R(\bm k,0)]^{-1}=0$.}
  \label{fig:FS-self-energy}
\end{figure}

Figure~\ref{fig:FS-self-energy} shows the total self-energy $\Sigma^R$,
the background $\Sigma_{\rm H}^R$, and their difference
$\Sigma_{\rm pg}^R\equiv\Sigma^R-\Sigma_{\rm H}^R$ at the Fermi surface.
By Eqs.~\eqref{eq:partition}, \eqref{eq:GFL}, and \eqref{eq:Sigma}, this
difference is the contribution of $t_{\rm pair}(Q)=[1-W(q)]t(Q)$ to the
self-energy convolution. Its imaginary part has a narrow minimum near
$\omega=0$, while its real part varies rapidly and changes sign in the
same region. The background self-energy varies over a broader frequency
range. Thus, although $W$ is not a frequency projection, the resulting
self-energy difference is concentrated at low frequencies in this state.

The retarded propagators follow from the Dyson equations, and their
spectral functions, which give the distribution of single-particle
excitation weight over energy and momentum, are
\begin{equation}
\begin{aligned}
  A(\bm k,\omega)&=-\frac1\pi{\rm Im}\,G^R(\bm k,\omega),\\
  \widetilde A_0(\bm k,\omega)&=-\frac1\pi{\rm Im}\,\widetilde G_0^R(\bm k,\omega).
\end{aligned}
  \label{eq:spectral}
\end{equation}
The low-energy noncondensed pairs couple particle-like and hole-like
excitations near the Fermi surface. The frequency dependence of their
self-energy contribution redistributes low-energy spectral weight into
two branches. The dispersive real part and the low-frequency minimum in the imaginary
part in Fig.~\ref{fig:FS-self-energy} illustrate this dynamical pairing
contribution; damping broadens the spectral structures and allows the
depletion to remain partially filled.

\begin{figure}[tbh]
  \centering
  \includegraphics[width=0.92\columnwidth]{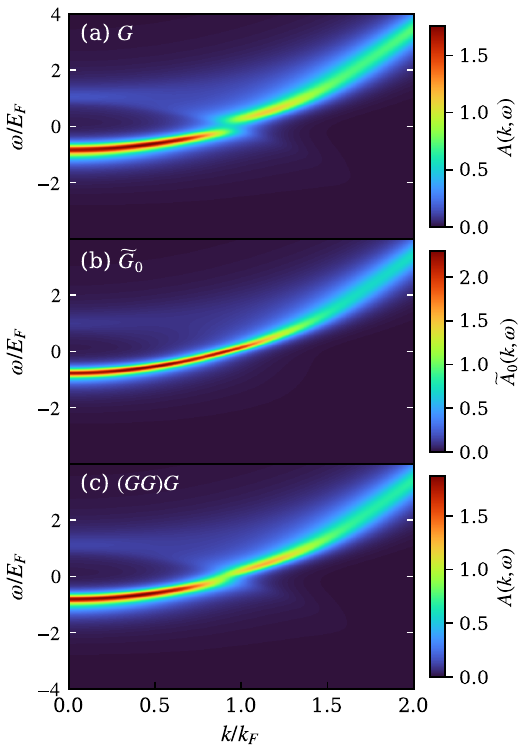}
  \vspace*{-0.5cm}
  \caption{Qualitative comparison of spectral functions in units of
  $E_F^{-1}$: (a) $A$ and (b) $\widetilde A_0$ in the Popov theory, and
  (c) $A$ in the $(GG)G$ theory. Each spectrum uses its own $k_F$ and
  $E_F$, with independent color scales. The Popov parameters in (a,b)
  are those of Fig.~\ref{fig:FS-self-energy}; panel (c) is at unitarity
  and at the $(GG)G$ theory's own transition temperature,
  $T_c/T_F=0.154$.}
  \label{fig:spectra}
\end{figure}

The Popov spectrum in Fig.~\ref{fig:spectra}(a) shows two branches with a
clear depletion of spectral weight near $\omega=0$, characteristic of a
pseudogap. This depletion is weaker in the $(GG)G$ spectrum in panel (c).
The spectrum of $\widetilde G_0$ in panel (b) has a single broadened branch crossing
zero frequency. This spectral contrast complements the similar values
of $T_c$ and $\mu$ obtained by the two theories near unitarity.

\section{Conclusions}
\label{sec:conclusion}

We have extended the $G_0G$ pairing-fluctuation theory beyond the ladder
approximation by incorporating Popov-type pair--pair interactions guided
by the equations of motion. Exchange corrections give a symmetric pair
susceptibility, with the term dressing both constituent fermion lines
retained in factorized form. The full self-energy convolution is evaluated
without the pseudogap approximation, using a hole propagator dressed
only by the background self-energy rather than the full $G$ of the
$(GG)G$ theory.

At unitarity, interpolation gives $T_c/E_F\simeq0.156$ and
$\mu/E_F\simeq0.405$. The BEC limit of $T_c$ is approached from below,
while the weak-coupling results recover the Hartree correction to $\mu$
and the BCS mean-field limit of $T_c$. The self-energy contains a
low-frequency pairing contribution on a broader normal-state background.
At $T_c$ near unitarity, the single-particle spectrum exhibits a clear
pseudogap, with two branches and depleted low-energy spectral weight,
whereas $\widetilde G_0$ retains a single branch crossing zero
frequency. The pseudogap thus survives without imposing a BCS-form
self-energy, retaining the normal-state pairing physics that motivates
our $G_0G$ starting point in light of experiments on unitary Fermi gases
and strongly paired superconductors~\cite{li2024pseudogap,chen2024}.
The stronger spectral depletion than in $(GG)G$ shows that similar
transition temperatures need not imply similar single-particle excitations.

The approximation omits particle--hole screening, the modification of
the pairing interaction by density fluctuations of the fermions, and therefore does not
recover the GMB reduction of the BCS transition
temperature~\cite{gorkov1961,heiselberg2000}; screening also affects the
crossover regime~\cite{pisani2018gmb,pini2019}. It does not sum the full
dimer--dimer scattering series needed for $a_B\simeq0.6a_F$~\cite{petrov2004,brodsky2006},
or include the critical Bose fluctuations that raise $T_c$ above the
ideal-gas limit~\cite{baym1999,arnold2001,kashurnikov2001}. The background
partition uses equal-time occupations rather than a frequency-resolved
separation. Higher equations of motion provide a route to further
exchange corrections and an independently calculated three-pair vertex.

The present work extends pairing-fluctuation theory beyond the ladder
level while retaining the full fermionic self-energy. It allows the
effects of pair--pair interactions on the transition temperature and
single-particle spectrum to be examined within the same self-consistent
theory for continuum Fermi gases, with prospective applications to
optical-lattice Fermi Hubbard models.


\appendix

\onecolumngrid

\section{Diagrammatic expansion of the three-particle correlation function}
\label{app:L3}

\begin{figure}[bh]
  \includegraphics[width=0.92\textwidth]{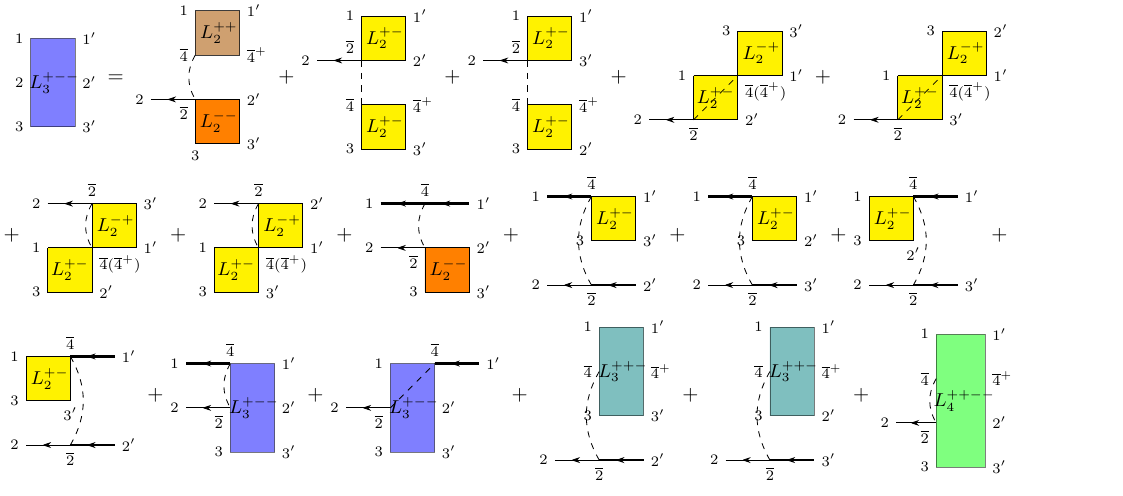}
  \caption{Diagrammatic expansion of $L_3^{+--}$ at its second incoming
  end, which has spin $-$. The internal fermion has spin $+$.
  All blocks retain their external fermion propagators; the final term
  contains the four-particle block $L_4^{++--}$.}
  \label{fig:app-L3-t2}
\end{figure}

Figure~\ref{fig:app-L3-t2} gives the diagrammatic form of
Eq.~\eqref{eq:L3-eom} for $L_3^{+--}$ differentiated at its second incoming
end (spin $-$), as used in Sec.~\ref{sec:exchange}.

%
\section{Pair occupations and background weight}
\label{app:background-weight}
%

\twocolumngrid

\begin{figure}
  \includegraphics[width=\linewidth]{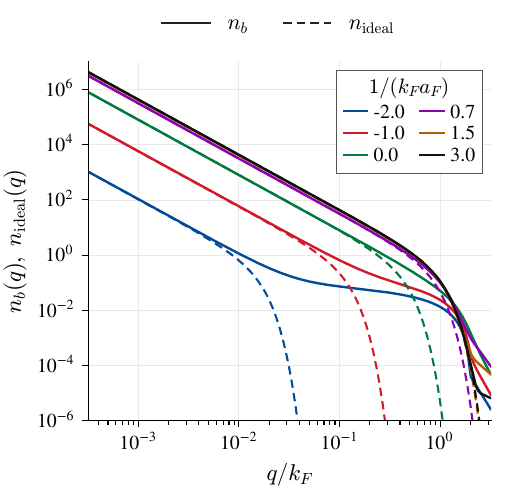}
  \caption{Pair occupations $n_b(q)$ (solid) and $n_{\rm ideal}(q)=b(Bq^2)$
  (dashed) at $T_c$ for six couplings $1/(k_Fa_F)$, distinguished by color.}
  \label{fig:occupations}
\end{figure}

\begin{figure}
  \includegraphics[width=\linewidth]{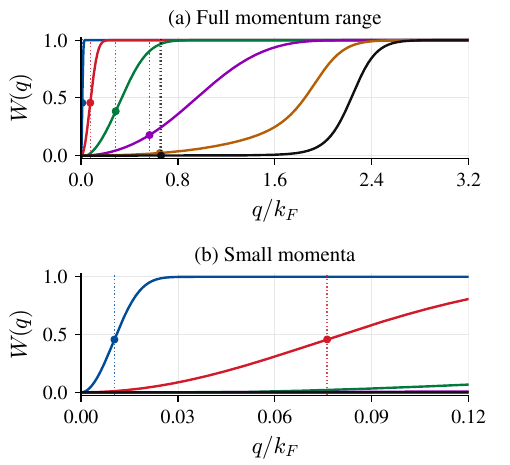}
  \caption{Background weight $W(q)$ for the states of Fig.~\ref{fig:occupations}:
  (a) full momentum range; (b) small momenta. The color legend in
  Fig.~\ref{fig:occupations} applies to both figures.
  Dotted lines and dots mark $q_c$, with $Bq_c^2=T_c$.}
  \label{fig:W}
\end{figure}

If $t$ consisted of the
pole~\eqref{eq:t-pole} only, $n_b$ would equal the Bose occupation
$n_{\rm ideal}$ of free pairs. The full sum $\Phi$ also contains the
continuum and the damping of the pairs. Where $n_b>n_{\rm ideal}>0$,
$W=(n_b-n_{\rm ideal})/n_b$ is the fraction of the pair
occupation not carried by the ideal pole. As $q\to0$ the pole dominates, and
$W(q)\to0$. The weight carries no explicit frequency dependence, but it is
determined by the full frequency dependence of $t$ and is recalculated at
each iteration.
For the real-frequency calculation in Sec.~\ref{sec:spectra}, we evaluate
the same occupation through its spectral representation,
$n_b(q)=-a_0\int (\dd\Omega/\pi)\,b(\Omega)\,{\rm Im}\,t^R(q,\Omega)$
and use the same ratio in Eq.~\eqref{eq:W}.

Figures~\ref{fig:occupations} and \ref{fig:W} show the two occupations and
the resulting weight for the self-consistent critical states at six
couplings. The thermal momentum $q_c$ is defined by $Bq_c^2=T_c$. At small
momenta the two occupations coincide,
$n_b\simeq n_{\rm ideal}\simeq T/(Bq^2)$, and $W\simeq0$. On the BCS
side $n_b$ departs from the Bose occupation already near $q_c$.
The ideal occupation falls off exponentially, while $n_b$ has a
broad plateau that extends to $q\sim2k_F$. This plateau reflects contributions beyond the ideal-pole occupation,
and $W$ rises to 1 within a narrow interval
above $q_c$. Toward the BEC side the two occupations agree up to $q\sim k_F$:
almost all pairs are long-lived bosons. For $1/(k_Fa_F)=1.5$ and $3$ the
weight stays small up to $q\approx1.5k_F$.

A large weight at large $q$ does not imply a large contribution to
$\Sigma_{\rm H}(K)$, since the size of $t$, the phase space, and the fermion line
in Eq.~\eqref{eq:GFL} also enter. In weak coupling $W\simeq1$ for all
$q\gg q_c$, so that $\Sigma_{\rm H}(K)$ contains the full mean-field shift. We use
this weak-coupling property of $W$ in Sec.~\ref{sec:bcs}.

\Needspace*{7\baselineskip}
\section{Formal three-pair contribution to the susceptibility}
\label{app:sixpoint}

\begin{figure}[!t]
\setlength{\abovecaptionskip}{6pt}
\centering
  \includegraphics[width=\columnwidth]{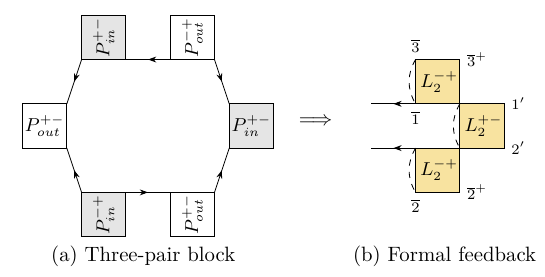}
  \caption{Formal three-pair structure. (a) A representative fermion
  connection between three incoming (gray $P_{\rm in}$) and three outgoing
  (white $P_{\rm out}$) pair blocks. (b) Schematic feedback into $L_2$
  after closing two pair channels, also shown as the last diagram in the
  lower row of Fig.~\ref{fig:pair-feedback}(b). Yellow blocks retain their fermion
  legs. The arrow indicates a formal contraction, not a derived identity
  for the complete six-point vertex.}
  \label{fig:app-sixpoint}
\end{figure}

The last term of Eq.~\eqref{eq:chiP} involves a propagating pair and two
medium pairs. A block with three incoming and three outgoing pair legs
provides a formal way to organize such a contribution
[Fig.~\ref{fig:app-sixpoint}(a)]. Here ``six-point'' counts pair legs;
it is distinct from $L_3$, whose six external ends are fermionic. The
blocks $P_{\rm in}$ and $P_{\rm out}$ in the figure denote external pair
blocks with their fermion legs amputated, as for $P_2$ in
Fig.~\ref{fig:exchange}; their superscripts specify the constituent-spin
ordering.

Closing two incoming--outgoing pair channels with the medium propagators
$t(Q_1)$ and $t(Q_2)$ leaves a correction to the remaining pair
[Fig.~\ref{fig:app-sixpoint}(b)]. We retain the factorized term
\begin{equation}
\begin{aligned}
  \chi_{DD}(Q)&\equiv\sum_KD(K)D(Q-K)\\
  &=\sum_{Q_1,Q_2}t(Q_1)t(Q_2)\,
    \mathcal V_6^{\rm fact}(Q,Q_1,Q_2),
\end{aligned}
  \label{eq:app-DD}
\end{equation}
where substitution of Eq.~\eqref{eq:D} gives
\begin{equation}
\begin{aligned}
  &\mathcal V_6^{\rm fact}(Q,Q_1,Q_2)\\
  &\quad=\sum_KG_0(K)G(K)G_0(Q-K)G(Q-K)\\
  &\qquad\times G(Q_1-K)G(Q_2-Q+K).
\end{aligned}
  \label{eq:app-V6fact}
\end{equation}
The three arguments label the pair momenta that are unchanged across this
contraction. Equation~\eqref{eq:app-V6fact} specifies only the diagonal
component selected by the product of the two line corrections, with one
medium pair assigned to each constituent fermion line. It does not specify the
complete six-point vertex or its other exchange permutations.
The last diagrams in the upper and lower rows of
Fig.~\ref{fig:pair-feedback}(b) show the source and iterative forms of this
same factorized contribution, respectively.

Equations~\eqref{eq:app-DD} and \eqref{eq:app-V6fact} specify the
factorized approximation, not an independently calculated three-pair vertex.
The retained term ensures that, for $W\equiv1$ and $\widetilde G_0=G$,
the identity $D=G-G_0$ reduces Eq.~\eqref{eq:chiP} to
$\sum_KG(K)G(Q-K)$.

\begin{figure}
\centering
  \includegraphics[width=\columnwidth]{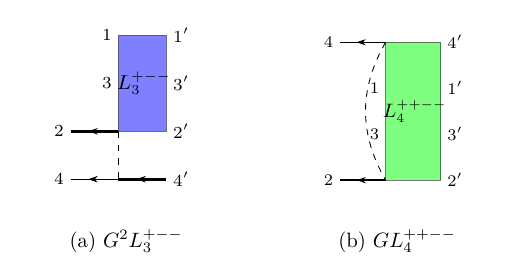}
  \caption{Representative connections from the expansion of the
  $L_4^{++--}$ equation: (a) $G^2L_3^{+--}$ and (b) $GL_4^{++--}$.
  The blocks retain their external fermion legs; line conventions follow
  Fig.~\ref{fig:hierarchy}.}
  \label{fig:app-L4-iterations}
\end{figure}

Expanding the equation of motion for $L_4^{++--}$ gives, among other
terms, the $G^2L_3^{+--}$ and $GL_4^{++--}$ connections shown in
Fig.~\ref{fig:app-L4-iterations}(a,b). Closing one positive-spin fermion
line and coupling it to the differentiated incoming negative-spin end
inserts these terms into the $L_3^{+--}$ equation. Combining their iterations with
the $GL_3^{+--}$ terms in that equation generates related three-pair
diagrams. These iterations illustrate how three-pair contributions arise
at higher levels of the hierarchy; the term retained here is the
factorized approximation specified above. The incoming-pair iteration is the second diagram
in the last row of Fig.~\ref{fig:app-L3-t2}.

\section{Pair interactions from fermion feedback in the BEC limit}
\label{sec:bec-limit}

In the BEC limit the residual interaction between composite pairs
(dimers, each made of two bound fermions) is characterized by the
dimer--dimer scattering length $a_B$. A single
fermion exchange gives the Born value $a_B=2a_F$~\cite{pieri2000}, whereas
the exact four-body result is $a_B\simeq0.6a_F$~\cite{petrov2004,brodsky2006}.

\begin{figure}[!t]
  \centering
  \includegraphics[width=0.9\columnwidth]{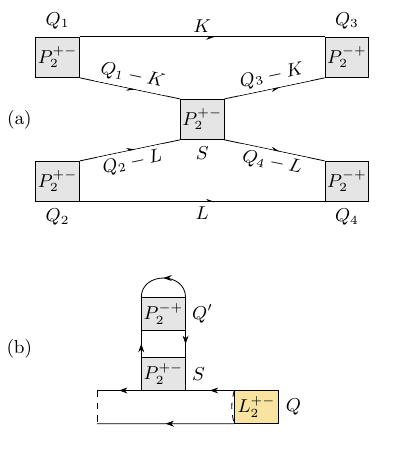}
  \vspace*{-5mm}
  \caption{(a) Indirect interaction between pairs. Gray $P_2$ blocks follow Fig.~\ref{fig:exchange};
  thin lines are $G_0$ in the leading BEC expansion. The central block is
  $t(S)$, with $S=Q_1+Q_2-K-L=Q_3+Q_4-K-L$.
  (b) Contribution obtained from Fig.~\ref{fig:exchange}(b) by expanding
  its $G(Q'-K)$ line to the $G_0^2\Sigma$ term of
  Eq.~\eqref{eq:bec-partner-expansion}. Closing (a) with $Q_1=Q_3=Q'$
  and $Q_2=Q_4=Q$ gives the same form. The yellow $L_2$ retains its external
  fermion propagators.}
  \label{fig:indirect-pair}
\end{figure}

The fully dressed fermion propagator $G(Q'-K)$ in $D(K)$ also contains
an indirect interaction between pairs. Its Dyson expansion is
\begin{equation}
\begin{aligned}
  G(Q'-K)&=G_0(Q'-K)\\
  &\quad+G_0^2(Q'-K)\Sigma(Q'-K)+\cdots.
\end{aligned}
  \label{eq:bec-partner-expansion}
\end{equation}
Here $\Sigma$ is the single-particle self-energy of Eq.~\eqref{eq:Sigma}.
Inserting the $G_0^2\Sigma$ term for the $G(Q'-K)$ line in
Fig.~\ref{fig:exchange}(b) gives Fig.~\ref{fig:indirect-pair}(b), after
rearranging the fermion lines. The self-energy insertion introduces another
pair propagator through Eq.~\eqref{eq:Sigma}. At leading order in the BEC
expansion, the fermion lines are $G_0$. Opening the medium-pair contraction
in Fig.~\ref{fig:indirect-pair}(b) gives the corresponding pair--pair
interaction of Fig.~\ref{fig:indirect-pair}(a).

For this indirect process, Ref.~\cite{pini2019} obtains the BEC correction
$\delta a_B=-0.842a_F$, including the contributions from the two equivalent
fermion lines. Together with the Born term, this gives the effective value
\begin{equation}
  a_B^{\rm Born}+\delta a_B=(2-0.842)a_F=1.158a_F.
  \label{eq:bec-indirect}
\end{equation}
This indirect contribution is thus already implicit in the full fermion
line of Fig.~\ref{fig:exchange}(b). Recovering the exact four-body result
requires additional scattering processes. In a separate work, we treat
repeated pair scattering on a zero-temperature mean-field
background~\cite{zhang_pairpair}.

At $T_c$, we compare the thermodynamic boson chemical potential with the Hartree--Fock
expression for a normal dilute Bose gas,
\begin{equation}
  \mu_B=2\mu+\varepsilon_0\simeq\frac{8\pi a_Bn_B}{m_B},
  \label{eq:bec-boson-mu}
\end{equation}
where $n_B=n/2$ and $m_B=2m$. Unlike the pole chemical potential in
Eq.~\eqref{eq:t-pole}, $\mu_B$ includes the static bosonic self-energy
and need not vanish at $T_c$. Since
$\varepsilon_0/(2E_F)=1/(k_Fa_F)^2$, the pointwise estimate
$R_B=\frac{3\pi}{2k_Fa_F}[\mu/E_F+\frac{1}{(k_Fa_F)^2}]$ tends to $a_B/a_F$ as $1/(k_Fa_F)\to\infty$.
At the largest coupling considered, $1/(k_Fa_F)=3$, it gives
$R_B=1.123$, compared with $1.139$ for $(GG)G$ at $1/(k_Fa_F)\simeq3$.

With the binding term fixed, we fit
\begin{gather}
  \frac{\mu}{E_F}=-\frac{1}{(k_Fa_F)^2}+A k_Fa_F+b_2(k_Fa_F)^2+b_3(k_Fa_F)^3,\nonumber\\
  \left(\frac{a_B}{a_F}\right)_{\rm fit}=\frac{3\pi}{2}A.
  \label{eq:bec-fit}
\end{gather}
The fit gives $(a_B/a_F)_{\rm fit}\simeq1.16$ for the effective pair
interaction entering $L_2$. Within the present approximation, the isolated
exchange kernel with four external pair legs in Fig.~\ref{fig:exchange}(a)
still gives $a_B/a_F=2$
at $T_c$ to leading BEC order. Retaining or omitting fermion feedback
changes the vertex contractions into $L_2$: the full $G$ in
Fig.~\ref{fig:exchange}(b) introduces additional contractions of the $P_2$
blocks, including the indirect process of Fig.~\ref{fig:indirect-pair}(a).
Figures~\ref{fig:exchange} and \ref{fig:indirect-pair} illustrate the
corresponding processes; the fitted coefficient is obtained from the
self-consistent chemical potential.

\bibliography{references}

\end{document}